\documentclass[12pt]{article}
\usepackage[letterpaper,margin=1in]{geometry}
\usepackage[T1]{fontenc}
\usepackage{lmodern,amsmath,amssymb,amsthm,mathtools,microtype}
\usepackage{booktabs}
\usepackage{xcolor}
\usepackage[colorlinks=true,linkcolor=blue!40!black,citecolor=blue!40!black,urlcolor=blue!40!black]{hyperref}
\newtheorem{theorem}{Theorem}
\newtheorem{claim}[theorem]{Claim}
\newtheorem{lemma}[theorem]{Lemma}

\newtheorem{proposition}[theorem]{Proposition}
\theoremstyle{remark}

\newcommand{\E}{\mathbb E}
\newcommand{\F}{\mathbb F_2}
\newcommand{\R}{\mathbb R}
\newcommand{\C}{\mathbb C}
\newcommand{\Z}{\mathbb Z}

\newcommand{\rank}{\operatorname{rank}}
\newcommand{\supp}{\operatorname{supp}}

\title{Symmetric Polynomials Are Nearly Optimal\\ for Modular Counting}
\author{
Kaave Hosseini\thanks{
Department of Computer Science, University of Rochester.
Email: \texttt{kaave.hosseini@rochester.edu}.
}
\and Emanuele Viola\thanks{Northeastern University.  Supported by NSF grant CCF-2430026.}
}
\date{}
\begin{document}
\maketitle
\vspace{-2em}

\begin{abstract}
We show that symmetric polynomials of degree at most $d$ over $\F$
achieve, up to a constant factor, the maximum correlation of degree-$d$
polynomials with the phase $e^{2\pi i|x|/r}$ for counting modulo $r$.
This establishes the conjecture of Ivanov, Pavlovic, and Viola (CCC 2023)
up to a constant factor. We also give an example showing that this
factor cannot be removed. Departing from previous proofs, we reduce the
problem for an arbitrary phase $e^{i\theta|x|}$ to counting modulo a
power of two $m>2d$, where we determine the maximum correlation exactly.
\end{abstract}

\section{Introduction}
Obtaining strong correlation bounds against low-degree polynomials over
$\F$ is a central problem in complexity theory. For background we refer the reader to the survey \cite{Viola} and the book~\cite{moti}.
For $d\ge\log n$, it was a longstanding open problem to exhibit an
explicit Boolean function whose correlation with degree-$d$ polynomials
over $\F$ is asymptotically smaller than the $O(d/\sqrt n)$ bound
known for majority. In a recent breakthrough, Chattopadhyay, Hatami,
Lee, Lovett, Tal, and Viola~\cite{CH} showed that the XOR of majorities
on disjoint blocks of $\Theta(d^2)$ bits, with a suitable choice of
block size, has correlation at most $\exp(-\Omega(n/d^2))$.  They also obtain an exponential upper bound with modular counting functions, which are among the most extensively studied
functions in this context.  However, their bounds are not tight.

We improve their upper bounds exponentially for modular counting
functions and obtain bounds that are tight up to a constant factor.
Following~\cite{Bourgain,Viola06,IPV}, we measure the correlation of a polynomial
$P:\F^n\to\F$ with the complex phase $e^{i\theta|x|}$, where $|x|$ is
the Hamming weight of $x$. For integers $n,d\ge 1$ and $\theta\in\R$, let
\[
 M_d(n,\theta)\coloneqq\max_{\deg P\le d}
 \left|\E_x(-1)^{P(x)}e^{i\theta|x|}\right|,
\]
where $x$ is uniform on $\F^n$. We identify functions from $\F^n$ to $\F$
with their unique multilinear polynomial representations and define their
degree accordingly.

\newpage
\begingroup
\setlength{\abovedisplayskip}{6pt}
\setlength{\belowdisplayskip}{6pt}
\begin{theorem} \label{thm:mod}
Let $m$ be the least power of two
strictly greater than $2d$. Let $\delta$ be the distance from $\theta$ to the
nearest multiple of $4\pi/m$, that is,
\[
 \delta\coloneqq\min_{a\in\Z}|\theta-4\pi a/m|.
\]
Then
\[
 \frac2\pi\cos^n(\delta/2)
 \le M_d(n,\theta)\le\cos^n(\delta/2).
\]
The lower bound is witnessed by a symmetric polynomial of degree at most $m/4$.
\end{theorem}
Since $\delta/2\le\pi/4$, the estimate
$\cos t=1-\Theta(t^2)$ for $0\le t\le\pi/4$ gives
\[
 \cos^n(\delta/2)=\exp(-\Theta(n\delta^2)).
\]
For counting modulo $r\ge2$, we take $\theta=2\pi/r$ in
Theorem~\ref{thm:mod}. We have the following cases.
\begin{enumerate}
\setlength{\itemsep}{2pt}
\item $r$ is not a power of two. For fixed $r$ and $1\le d=o(\sqrt n)$,
we have $\delta=\Theta_r(1/d)$. Indeed, $m/(2r)$ is not an integer
and its distance to the nearest integer is at least $1/r$.
Thus the maximum correlation is $\exp(-\Theta_r(n/d^2))$.
\item $r$ is a power of two and $d\ge r/2$. The standard binary
digit construction gives correlation at least $2/\pi$ (Section~\ref{sec:lower-bound}).
\item $r$ is a power of two and $d<r/2$. The zero polynomial is
optimal. The maximum correlation is $\cos^n(\pi/r)=\exp(-\Theta(n/r^2))$,
independently of $d$.
\end{enumerate}



A natural question is whether symmetric polynomials maximize correlation.  Indeed, this was addressed in several works.  Perhaps surprisingly, in the case of polynomials mod 3 vs the parity function, symmetric polynomials have \emph{exponentially worse} correlation than non-symmetric ones.  This was shown for degree 2 in \cite{Gre04} and for larger degrees in \cite{GreenKV-blocksym}.

For polynomials modulo two, Ivanov, Pavlovic, and Viola~\cite{IPV}
conjectured that symmetric polynomials maximize the correlation with
modular counting functions, such as counting modulo three. They proved the
quadratic case for sufficiently large $n$. Theorem~\ref{thm:mod} establishes
the conjecture up to a constant factor. Our next result shows that some
loss is necessary.

For a tuple $y=(y_1,\ldots,y_r)$, let $S_k(y)$ denote the $k$th
elementary symmetric polynomial over $\F$, given by
\[
 S_k(y)=\sum_{\substack{A\subseteq[r]\\ |A|=k}}\prod_{j\in A}y_j.
\]
We take $S_0(y)=1$ and $S_k(y)=0$ for $k>r$.
\begin{proposition}\label{thm:counter}
For every sufficiently large $n$, the degree-six polynomial
\[
 P(x)=S_4(x)+S_3(x)+S_2(x)
 +x_1x_2x_3\bigl(S_3(t)+S_1(t)\bigr),
\]
where $t=(x_4,\ldots,x_n)$, has correlation with
$e^{2\pi i|x|/3}$ at least $1.004$ times that of every
symmetric polynomial of degree at most six.
\end{proposition}
\endgroup

\newpage
\section{Proof of Theorem~\ref{thm:mod}}\label{sec:phases}

Our proof proceeds in three steps.
\begin{enumerate}
 \item We reduce the problem at the given angle $\theta$ to the same problem
 at a small angle $\delta$, the distance of $\theta$ to the nearest
 multiple of $4\pi/m$. Thus $0\le\delta\le 2\pi/m$.
 \item We show that to bound the correlation at $\delta$, it suffices
 to bound the correlation at $2\pi/m$.
 \item We determine the exact correlation at $2\pi/m$ using an algebraic argument.
\end{enumerate}

Choose $4\pi a/m$ to be a nearest multiple of $4\pi/m$ to $\theta$.
Changing the sign of $\theta$ conjugates the expectation, so by replacing
$\theta$ and $a$ by their negatives if necessary, we may write
\[
 \theta=\frac{4\pi a}{m}+\delta,\qquad 0\le\delta\le\frac{2\pi}{m}.
\]
The first step uses the following lemma to pass between these two angles.
For the lower bound we shift from $\delta$ to $\theta$ with $f\equiv1$.
For the upper bound we shift from $\theta$ to $\delta$ with $f=(-1)^P$.

\begin{lemma}[Shifting the angle]\label{lem:reduce}
Let $m\ge4$ be a power of two and let $\theta,\delta\in\R$ differ by
an integer multiple of $4\pi/m$. For every function $f:\{0,1\}^n\to\C$,
there is a symmetric polynomial $S$ over $\F$ of degree at most $m/4$ such that
\[
 \left|\E_x f(x)(-1)^{S(x)}e^{i\theta|x|}\right|
 \ge \frac{2}{\pi}\left|\E_x f(x)e^{i\delta|x|}\right|.
\]
\end{lemma}

To determine the maximum correlation at $\delta$, it suffices to consider
the endpoint $2\pi/m$, by the following lemma.

\begin{lemma}[Monotonicity of correlation]\label{lem:monotonicity}
Let $n,d\ge1$ and let $|\theta'|\le|\theta|<\pi$. Then
\[
 \frac{M_d(n,\theta')}{\cos^n(\theta'/2)}
 \le \frac{M_d(n,\theta)}{\cos^n(\theta/2)}.
\]
\end{lemma}

The denominators in Lemma~\ref{lem:monotonicity} are the correlations of the
zero polynomial at the respective angles. Indeed, for $|\theta|<\pi$,
\[
 M_0(n,\theta)=\left|\E_x e^{i\theta|x|}\right|
 =\left|\frac{1+e^{i\theta}}{2}\right|^n
 =\cos^n(\theta/2).
\]

We have thus reduced the problem to counting modulo $m$, which is a power
of two. At the angle $2\pi/m$, we show that the zero polynomial is optimal.

\begin{lemma}[Powers of two]\label{cl:powertwo}
Let $m\ge2$ be a power of two and let $d<m/2$. Then
\[
 M_d(n,2\pi/m)=\cos^n(\pi/m).
\]
\end{lemma}

For $d\le 2$, this was known for fixed $m$ and sufficiently large $n$
by the quadratic result of Ivanov, Pavlovic, and Viola~\cite[Theorem~5]{IPV}
and the elementary linear case.

\begin{proof}[Proof of Theorem~\ref{thm:mod}]
We first show that the zero polynomial is optimal at the small angle $\delta$.
Since $0\le\delta\le 2\pi/m$, Lemma~\ref{lem:monotonicity} lets us
compare the normalized correlations at $\delta$ and $2\pi/m$.
At $2\pi/m$, we can apply Lemma~\ref{cl:powertwo} since $d<m/2$.
It gives exactly the factor that appears in the denominator. Thus
\[
 \frac{M_d(n,\delta)}{\cos^n(\delta/2)}
 \le \frac{M_d(n,2\pi/m)}{\cos^n(\pi/m)}
 =\frac{\cos^n(\pi/m)}{\cos^n(\pi/m)}=1.
\]
Since the zero polynomial has correlation $\cos^n(\delta/2)$ at $\delta$,
it follows that
\[
 M_d(n,\delta)=\cos^n(\delta/2).
\]

For the lower bound, shift from $\delta$ to $\theta$.
Applying Lemma~\ref{lem:reduce} with $f\equiv1$ gives a symmetric
polynomial $S$ of degree at most $m/4$ with
\[
 \left|\E_x(-1)^{S(x)}e^{i\theta|x|}\right|
 \ge \frac{2}{\pi}\left|\E_x e^{i\delta|x|}\right|
 =\frac{2}{\pi}\cos^n(\delta/2).
\]

For the upper bound, we shift in the opposite direction.
Fix a polynomial $P$ of degree at most $d$. Applying Lemma~\ref{lem:reduce}
with $f(x)=(-1)^{P(x)}$ and the angles interchanged gives a symmetric polynomial $S$ of degree
at most $m/4$ such that
\[
 \frac{2}{\pi}\left|\E_x(-1)^{P(x)}e^{i\theta|x|}\right|
 \le \left|\E_x(-1)^{P(x)+S(x)}e^{i\delta|x|}\right|.
\]
Here we use the minimality of $m$. Since $m/2\le 2d$, we have $m/4\le d$.
Thus $\deg(P+S)\le\max\{\deg P,\deg S\}\le d$, so the right-hand side
is at most $M_d(n,\delta)$. We obtain
\begin{equation}\label{eq:shift-upper}
 \left|\E_x(-1)^{P(x)}e^{i\theta|x|}\right|
 \le \frac{\pi}{2}M_d(n,\delta)=\frac{\pi}{2}\cos^n(\delta/2).
\end{equation}

To remove the factor $\pi/2$, define
\[
 P^{\oplus k}(x^{(1)},\ldots,x^{(k)})
 =\sum_{j=1}^k P(x^{(j)}),
\]
where $x^{(1)},\ldots,x^{(k)}$ are disjoint blocks of $n$ variables each.
Since $\deg P^{\oplus k}\le d$, we can apply~\eqref{eq:shift-upper} to
$P^{\oplus k}$ on $kn$ variables. Writing $X=(x^{(1)},\ldots,x^{(k)})$
and using independence of the blocks, we obtain
\[
 \left|\E_x(-1)^{P(x)}e^{i\theta|x|}\right|^k
 =\left|\E_X(-1)^{P^{\oplus k}(X)}e^{i\theta|X|}\right|
 \le\frac{\pi}{2}\cos^{kn}(\delta/2).
\]
Taking $k$th roots reduces the factor $\pi/2$ to $(\pi/2)^{1/k}$.
Letting $k$ tend to infinity and maximizing over $P$ gives
\[
 M_d(n,\theta)\le\cos^n(\delta/2).
\]
\end{proof}

\subsection{Proof of Lemma~\ref{lem:reduce}}\label{sec:lower-bound}
We need the following consequence of Lucas's theorem.

\begin{claim}[Lucas's theorem, \cite{Fine47}]\label{cl:lucas}
Let $x\in\{0,1\}^n$ and write $|x|=\sum_{j\ge 0}w_j2^j$ in binary.
For any nonnegative integer $k=\sum_{j\ge 0}k_j2^j$ written in binary,
\[
 S_k(x)=\binom{|x|}{k}\bmod 2
 =\prod_{j:\,k_j=1}w_j
 =\prod_{j:\,k_j=1}S_{2^j}(x).
\]
Thus for any power of two $m\ge 2$, the binary digits of $|x|\bmod m$,
from least to most significant, are
\[
 S_1(x),\ S_2(x),\ S_4(x),\ \ldots,\ S_{m/2}(x).
\]
\end{claim}

To prove Lemma~\ref{lem:reduce}, write $\theta-\delta=4\pi a/m$ with $a\in\Z$. Let $L=m/2$ and
$\omega=e^{2\pi i/L}$, so $e^{i\theta|x|}=\omega^{a|x|}e^{i\delta|x|}$.
Reducing $a$ modulo $L$ leaves this identity unchanged, so assume $0\le a<L$.
For $0\le c<L$, let
\[
 P_c(x)=S_{m/4}(\underbrace{x,\ldots,x}_{a\text{ copies}},
                    \underbrace{1,\ldots,1}_{c\text{ ones}}).
\]
By Claim~\ref{cl:lucas}, $P_c(x)$ is the binary digit of $a|x|+c$
of place value $m/4$. Thus $P_c$ is symmetric and has degree at most $m/4$.

As $c$ runs through the residues modulo $L$, the sign $(-1)^{P_c(x)}$
is positive when $a|x|+c$ lies in the first half of the residues and
negative when it lies in the second half. Since $\omega^{L/2}=-1$,
the two halves contribute equally, giving
\[
 \frac1L\sum_{c=0}^{L-1}\omega^{a|x|+c}(-1)^{P_c(x)}
 =\frac2L\sum_{j=0}^{L/2-1}\omega^j
 =\frac4{L(1-\omega)}.
\]
Multiply by $f(x)e^{i\delta|x|}$ and average over $x$. Using
$\omega^{a|x|}e^{i\delta|x|}=e^{i\theta|x|}$ gives
\[
 \frac1L\sum_{c=0}^{L-1}\omega^c
 \E_x f(x)(-1)^{P_c(x)}e^{i\theta|x|}
 =\frac4{L(1-\omega)}\E_x f(x)e^{i\delta|x|}.
\]
Since $|\omega^c|=1$, the triangle inequality gives
\[
 \max_{0\le c<L}\left|\E_x f(x)(-1)^{P_c(x)}e^{i\theta|x|}\right|
 \ge \frac4{L|1-\omega|}
 \left|\E_x f(x)e^{i\delta|x|}\right|.
\]
Taking $S=P_c$ for a maximizing $c$ proves the lemma, since
\[
 \frac4{L|1-\omega|}=\frac2{L\sin(\pi/L)}>\frac2\pi.
\]

\subsection{Proof of Lemma~\ref{lem:monotonicity}}
We use an analytic argument.
The main idea is to express the correlation at an arbitrary angle in terms
of the noise operator at a purely imaginary noise parameter.
We first recall the definition of the noise operator and its basic properties.

\paragraph{The noise operator.}
For a function $f:\{0,1\}^n\to\C$ and a complex number $z$, define
\[
 T_z f(x)\coloneqq\E_y f(y)\prod_{j=1}^n(1+z(-1)^{x_j+y_j}).
\]
For real $\rho\in[-1,1]$, $T_\rho f(x)$ is the expectation of $f$
after independently flipping each bit of $x$ with probability
$(1-\rho)/2$. Consequently,
\begin{equation}\label{eq:real-contraction}
 \|T_\rho f\|_\infty\le\|f\|_\infty\qquad(-1\le\rho\le1).
\end{equation}

Writing $\widehat f(A)=\E_x f(x)(-1)^{\sum_{j\in A}x_j}$ for the Fourier
coefficients of $f$, the operator $T_z$ multiplies $\widehat f(A)$ by $z^{|A|}$. In particular, the noise operators satisfy the semigroup property
\begin{equation}\label{eq:noise-semigroup}
 T_zT_w=T_{zw}\qquad(z,w\in\C).
\end{equation}
The noise operator also commutes with translations on $\F^n$.

Our use of the noise operator at purely imaginary parameters is motivated
by the first author's work on completions of Gap Hamming~\cite{ghd}.
There, bounds on the growth of the noise polynomial in the complex plane
give short proofs of the correlation and level-one Fourier growth bounds
of Girish, Sinha, Tal, and Wu~\cite{GSTW} for randomized communication
protocols~\cite[Appendix~A]{ghd}.

The following identity relates the correlation at angle $t$ to the noise
operator at $z=-i\tan(t/2)$.

\begin{claim}\label{cl:noise-correlation}
For every $f:\{0,1\}^n\to\C$ and $|t|<\pi$,
\[
 \frac{\E_x f(x)e^{it|x|}}{\E_x e^{it|x|}}
 =(T_{-i\tan(t/2)}f)(0^n).
\]
\end{claim}
\begin{proof}
By independence of the coordinates,
\[
 \frac{\E_x f(x)e^{it|x|}}{\E_x e^{it|x|}}
 =\E_x f(x)\prod_{j=1}^n\frac{2e^{itx_j}}{1+e^{it}}
 =\E_x f(x)\prod_{j=1}^n\bigl(1-i\tan(t/2)(-1)^{x_j}\bigr).
\]
The identity follows from the definition of the noise operator.
\end{proof}

To finish the proof, recall from Claim~\ref{cl:noise-correlation} that for every polynomial $P$ of degree
at most $d$ and every $|\theta|<\pi$,
\[
 \left|(T_{-i\tan(\theta/2)}(-1)^P)(0^n)\right|
 =\frac{\left|\E_x(-1)^{P(x)}e^{i\theta|x|}\right|}{\cos^n(\theta/2)}.
\]
For any $y\in\F^n$, the translate $P_y(x)=P(x+y)$ has the same degree
as $P$. Since the noise operator commutes with translations, evaluating
$T_z(-1)^P$ at $y$ gives the same value as evaluating $T_z(-1)^{P_y}$
at $0^n$. Thus maximizing over $P$ already allows every evaluation point,
and
\[
 \frac{M_d(n,\theta)}{\cos^n(\theta/2)}
 =\max_{\deg P\le d}\bigl\|T_{-i\tan(\theta/2)}(-1)^P\bigr\|_\infty.
\]
If $\theta=0$, then $\theta'=0$ and equality holds. Otherwise, set
$\rho=\tan(\theta'/2)/\tan(\theta/2)\in[-1,1]$. By
\eqref{eq:noise-semigroup} and~\eqref{eq:real-contraction},
\[
 \|T_{-i\tan(\theta'/2)}f\|_\infty
 =\|T_\rho T_{-i\tan(\theta/2)}f\|_\infty
 \le\|T_{-i\tan(\theta/2)}f\|_\infty.
\]
Taking $f=(-1)^P$ and maximizing over $\deg P\le d$ proves the inequality.

\subsection{Proof of Lemma~\ref{cl:powertwo}}\label{sec:powers}
We will compare the distribution of
$|x|+(m/2)P(x)$ modulo $m$ with that of $|x|$ itself. We use the
following estimate for the latter distribution.

\begin{claim}[{\cite[Claim~43]{IPV}}]\label{cl:weight}
Let $r\ge2$ be an integer. For every residue $a$ modulo $r$,
\[
 \left|\Pr[|x|\equiv a\,(\mathrm{mod}\,r)]-\frac1r\right|
 \le\cos^n(\pi/r).
\]
\end{claim}

The lower bound in Lemma~\ref{cl:powertwo} follows by taking the zero polynomial, since independence
of the coordinates gives
\[
 \left|\E_x e^{2\pi i|x|/m}\right|
 =\left|\frac{1+e^{2\pi i/m}}{2}\right|^n
 =\cos^n(\pi/m).
\]

For the upper bound, fix a polynomial $P$ of degree
at most $m/2-1$ and assume for now that $n\ge m-1$.
At angle $2\pi/m$ we can absorb the sign into the phase,
\[
 (-1)^{P(x)}e^{2\pi i|x|/m}
 =e^{\frac{2\pi i}{m}(|x|+(m/2)P(x))}.
\]
We show that $|x|+(m/2)P(x)$ is nearly uniform modulo $m$ when $x$
is drawn uniformly from $\{0,1\}^n$. More precisely, for each
$b\in\{0,\ldots,m-1\}$, let $Q_b$ be the indicator function
\[
 Q_b(x)=\mathbf 1\!\left[|x|+(m/2)P(x)\equiv b\pmod m\right].
\]
We will show that for every $b$,
\begin{equation}\label{eq:overview-support}
 \Pr[Q_b(x)=1]\ge \frac1m-\cos^n(\pi/m).
\end{equation}

We first show how Equation~\eqref{eq:overview-support} implies
the desired upper bound. Write $p_b=\Pr[Q_b(x)=1]$ and
$L=1/m-\cos^n(\pi/m)$. Since
$\sum_be^{2\pi ib/m}=0$ and $p_b-L\ge0$,
\[
 \left|\E_x(-1)^{P(x)}e^{2\pi i|x|/m}\right|
 =\left|\sum_b(p_b-L)e^{2\pi ib/m}\right|
 \le\sum_b(p_b-L)=m\cos^n(\pi/m).
\]

Applying this bound to the sum of $k$ disjoint copies of $P$, as in
the proof of the upper bound, gives for $kn\ge m-1$
\[
 \left|\E_x(-1)^{P(x)}e^{2\pi i|x|/m}\right|^k
 \le m\cos^{kn}(\pi/m).
\]
Taking $k$th roots and letting $k\to\infty$ proves
the desired upper bound for every $n$.

It remains to prove Equation~\eqref{eq:overview-support}.
The key observation is that \emph{the highest-degree part of $Q_b$ is
$S_{m-1}$, independently of $P$}. To see this, recall from Claim~\ref{cl:lucas} that the binary
digits of $|x|\bmod m$ are $S_1,S_2,\ldots,S_{m/2}$. Adding $(m/2)P(x)$
simply replaces the last digit by $S_{m/2}+P$. Thus, writing
$b=(b_{k-1}\cdots b_0)_2$, where $m=2^k$, we have
\[
 Q_b=\prod_{j=0}^{k-2}(1+b_j+S_{2^j})
 \cdot(1+b_{k-1}+S_{m/2}+P).
\]
Since $\deg P<m/2$, the only contribution of degree $m-1$ comes from
the product of the $S_{2^j}$ terms. Since $m-1=2^k-1$ has all $k$
binary digits equal to one, Claim~\ref{cl:lucas} gives
\[
 \prod_{j=0}^{k-1}S_{2^j}(x)
 =S_{m-1}(x)
 =\mathbf 1[|x|\equiv m-1\pmod m].
\]

Since the highest-degree part of $Q_b$ is $S_{m-1}$, we can apply
the polynomial support bound in Claim~\ref{lem:support} below.
With $c=\lfloor(n-m+1)/2\rfloor$, Claims~\ref{lem:support} and~\ref{cl:weight}
give
\[
 \Pr[Q_b(x)=1]\ge \Pr[|x|\equiv c\pmod m]
 \ge \frac1m-\cos^n(\pi/m),
\]
which proves~\eqref{eq:overview-support}.

\newcommand{\PolynomialSupportStatement}{%
Let $Q:\F^n\to\F$ have degree at most $d$, where $1\le d\le n$, with degree-$d$ part
$S_d$. Suppose $m\coloneqq d+1$ is a power of two and let
$a\coloneqq\lfloor(n-d)/2\rfloor$. Then
\[
 \Pr[Q(x)\ne0]\ge \Pr[|x|\equiv a\,(\mathrm{mod}\,m)].
\]
}
\begin{claim}[Polynomial support]\label{lem:support}
\PolynomialSupportStatement
\end{claim}

Finally, we prove Claim~\ref{lem:support} by combining Smolensky's classical
dimension-counting argument~\cite{Smolensky87} with the Linial--Rothschild
rank formula~\cite{LinialRothschild}.

\begin{proof}[Proof of Claim~\ref{lem:support}]
Writing
$x^A=\prod_{i\in A}x_i$, observe that every function $x^AQ$ vanishes
outside $\supp Q=\{x\in\{0,1\}^n:Q(x)\ne0\}$. Since each such function is determined by its values
on $\supp Q$,
\begin{equation}\label{eq:support-dimension}
 |\supp Q|\ge \dim_{\F}\operatorname{span}\{x^AQ:A\subseteq[n]\}.
\end{equation}

To lower-bound this dimension, we examine the highest-degree terms of
these products. Let $A\subseteq[n]$ have size $k\le n-d$. Recall that
\[
 Q(x)=\sum_{|B|=d}x^B+\text{lower-degree terms}.
\]
Since $x^Ax^B=x^{A\cup B}$, only sets $B$ disjoint from $A$ contribute
to the degree-$(k+d)$ part of $x^AQ(x)$. Thus
\[
 x^AQ(x)=\sum_{\substack{T\supseteq A\\|T|=k+d}}x^T
 +\text{lower-degree terms}.
\]

For $0\le s\le t\le n$, let $W_{s,t}$ denote the classical inclusion
matrix~\cite{LinialRothschild,Frankl} over $\F$, whose rows and columns
are indexed by $s$-subsets and $t$-subsets of $[n]$, respectively,
with entries
\[
 W_{s,t}(A,T)=
 \begin{cases}
  1 & \text{if } A\subseteq T,\\
  0 & \text{otherwise}.
 \end{cases}
\]

For every $A\subseteq[n]$ of size $k$ and $T\subseteq[n]$ of size $k+d$,
the coefficient of $x^T$ in $x^AQ(x)$ is exactly $W_{k,k+d}(A,T)$.
For each $k$, choose the products $x^AQ$ corresponding to a maximal
set of linearly independent rows of $W_{k,k+d}$. The chosen products
are linearly independent even across different values of $k$. Indeed,
if there were a nontrivial linear relation among them, let $k$ be the
largest $|A|$ appearing with a nonzero coefficient. Comparing terms of
degree $k+d$ would give a nontrivial linear relation among the chosen
rows of $W_{k,k+d}$, a contradiction.

Since we chose $\rank_{\F} W_{k,k+d}$ products for each $k$,
counting all the chosen products and applying
\eqref{eq:support-dimension} gives
\begin{equation}\label{eq:support-ranks}
 |\supp Q|\ge \dim_{\F}\operatorname{span}\{x^AQ:A\subseteq[n]\}
 \ge\sum_{k=0}^{n-d}\rank_{\F} W_{k,k+d}.
\end{equation}

To compute these ranks, we use the following formula in the form given
by Wilson~\cite[Theorem~1]{Wilson}. We take binomial coefficients outside
their usual range to be zero.

\begin{theorem}[Linial--Rothschild rank formula]\label{fact:inclusion-rank}
Let $0\le s\le t$ with $s+t\le n$. Over $\F$,
\[
 \rank_{\F} W_{s,t}=
 \sum_{\substack{0\le i\le s\\ \binom{t-i}{s-i}\text{ odd}}}
 \left(\binom ni-\binom n{i-1}\right).
\]
\end{theorem}

For $0\le k\le a=\lfloor(n-d)/2\rfloor$, we have $k+(k+d)\le n$,
so we can take $s=k$ and $t=k+d$ in Theorem~\ref{fact:inclusion-rank}.
The binomial coefficient in the sum is $\binom{k+d-i}{d}$.
Since $m$ is a power of two, the binary expansion of $d=m-1$
consists of $\log_2 m$ ones. By Lucas's theorem, the coefficient is odd
exactly when the last $\log_2 m$ bits of $k+d-i$ are all ones. Equivalently,
\[
 k+d-i\equiv m-1\pmod m
 \quad\Longleftrightarrow\quad i\equiv k\pmod m.
\]
Thus
\[
 \rank W_{k,k+d}=\sum_{\substack{0\le i\le k\\i\equiv k\pmod m}}
 \left(\binom ni-\binom n{i-1}\right).
\]
For fixed $\ell\ge0$, the terms with $i=k-\ell m$ telescope as $k$
runs from $\ell m$ to $b$. Thus, for every $0\le b\le a$, summing over $k$ and telescoping yields
\[
 \sum_{k=0}^{b}\rank W_{k,k+d}=\sum_{\ell\ge0}\binom n{b-\ell m}.
\]
Taking complements and transposing gives $\rank W_{k,k+d}=\rank W_{n-d-k,n-k}$.
Let $a'\coloneqq n-d-a-1$. Using the last identity for the two halves
of the sum (with an empty sum when $a'=-1$), we obtain
\begin{align*}
 \sum_{k=0}^{n-d}\rank W_{k,k+d}
 &=\sum_{\ell\ge0}\left(\binom n{a-\ell m}+\binom n{a'-\ell m}\right)\\
 &=\sum_{\substack{0\le j\le n\\j\equiv a\pmod m}}\binom nj,
\end{align*}
where the second equality uses $n-a'=a+m$ and binomial symmetry.
Combining this identity with~\eqref{eq:support-ranks} and dividing by
$2^n$ gives the claimed inequality.
\end{proof}

\section{Proof of Proposition~\ref{thm:counter}}\label{sec:symmetry}


We first show that the symmetric polynomial
\[
 Q(x)=S_4(x)+S_3(x)+S_2(x)
\]
has asymptotically optimal correlation among symmetric polynomials
of degree at most six. We then show that a simple nonsymmetric
modification of $Q$ increases its correlation by a constant factor.

Let us first describe the modification. Write $x=(x_1,x_2,x_3,t)$.
Observe that for every $t$, the inputs $(0,0,0,t)$ and $(1,1,1,t)$
have the same Hamming weight modulo three. In particular, the target
phase takes the same value on these two inputs, although $Q$ may
take different values on them. Our modification is simply to set
\[
 P(1,1,1,t)=Q(0,0,0,t)
\]
and leave the value of $Q$ unchanged on all other inputs.

Interestingly, we can do this while keeping the degree at most six.
Indeed, expanding the elementary symmetric polynomials over $\F$ gives
\begin{align*}
 Q(0,0,0,t)&=S_4(t)+S_3(t)+S_2(t),\\
 Q(1,1,1,t)&=S_4(t)+S_2(t)+S_1(t).
\end{align*}
The sum of these two polynomials has degree only three. Hence the
modified polynomial is precisely
\[
 P(x)=Q(x)+x_1x_2x_3\bigl(S_3(t)+S_1(t)\bigr),
\]
as stated in Proposition~\ref{thm:counter}.

\paragraph{The best symmetric correlation.}
Let $s(j)$ be the sign of a symmetric polynomial of degree at most six
on inputs of weight $j$. By Claim~\ref{cl:lucas}, $s$ has period eight.
Write $\phi=2\pi/3$, $\omega=e^{2\pi i/8}$, $u=e^{-i\pi/12}$,
and $\lambda=(1+u)/2$. By~\cite[Lemma~2.2 and the proof of Theorem~4.2]{GreenKV-blocksym},
\[
 \E_x s(|x|)e^{i\phi|x|}
 =c_s\lambda^n+O\bigl(\cos^n(\pi/12)\bigr),
 \qquad c_s=\frac18\sum_{j=0}^7 s(j)\omega^{3j}.
\]
One can verify, for example by checking all $256$ choices of the signs
$s(0),\ldots,s(7)$, that $Q$ maximizes $|c_s|$.
Since $|\lambda|=\cos(\pi/24)>\cos(\pi/12)$, it follows that $Q$ is
asymptotically optimal among symmetric polynomials of degree at most six.

\paragraph{The advantage of the nonsymmetric polynomial.}
We compare $P$ and $Q$ by conditioning on the first three bits.
Let $s$ now denote the sign of $Q$ and put
$B=\E_t(-1)^{Q(t)}e^{i\phi|t|}$, where $t$ is uniform on $\{0,1\}^{n-3}$.
If the first three bits have weight $r$, the sign of $Q$ is $s(|t|+r)$.
Replacing $s(j)$ by $s(j+r)$ multiplies $c_s$ by $\omega^{-3r}$.
Including the phase of the fixed bits gives
\[
 e^{i\phi r}\omega^{-3r}=e^{-i\pi r/12}=u^r.
\]
Thus, writing $\tau=\cos(\pi/12)$, we obtain
\[
 \E_t(-1)^{Q(x)}e^{i\phi|x|}=u^rB+O(\tau^{n-3}).
\]

For $P$, the only difference occurs when $r=3$. Recall that
\[
 P(1,1,1,t)=Q(0,0,0,t).
\]
Since $e^{3i\phi}=1$, the conditional expectation in this case
is exactly $B$ instead of $u^3B+O(\tau^{n-3})$.

Averaging over the eight assignments to the first three bits,
we therefore obtain
\begin{align*}
 \E_x(-1)^{Q(x)}e^{i\phi|x|}
 &=\frac{B}{8}(1+3u+3u^2+u^3)+O(\tau^{n-3}),\\
 \E_x(-1)^{P(x)}e^{i\phi|x|}
 &=\frac{B}{8}(1+3u+3u^2+1)+O(\tau^{n-3}).
\end{align*}

Consequently, the ratio of the two correlations tends to
\[
 \frac{|2+3u+3u^2|}{|(1+u)^3|}
 =1.004807\ldots.
\]
An easy way to see why this ratio is strictly greater than one
is to observe that
\[
 2+3u+3u^2=(1+u)^3+(1-u^3),
\]
and the two summands on the right are perpendicular in the complex
plane. Indeed, since $u=e^{-i\pi/12}$, we have
\begin{align*}
 (1+u)^3&=8\cos^3(\pi/24)e^{-i\pi/8},\\
 1-u^3&=2i\sin(\pi/8)e^{-i\pi/8}.
\end{align*}

Since $Q$ is asymptotically optimal among symmetric polynomials
of degree at most six, it follows that, for all sufficiently large
$n$, the correlation of $P$ is at least $1.004$ times that of
every symmetric polynomial of degree at most six.
\paragraph{AI statement.}
K.H.\ discovered the correlation upper bound by accident while
chatting with Astra 6.2 to understand the contractibility of low-degree
polynomials under imaginary noise. In hindsight, the two problems were
equivalent. The original motivation was to study level-$k$ Fourier bounds,
following earlier work on complex noise~\cite{ghd}. Independently, E.V.\ was studying the conjecture in~\cite{IPV}.
The authors have significantly simplified the presentation of all the
proofs and added discussions with the aid of LLMs.

\paragraph{Acknowledgments.}
The authors thank the Simons Institute for the Theory of Computing for its
hospitality. Part of this work was conducted while both authors were
participants in the Fall 2026 program on \emph{Pseudorandomness \& High-Dimensional Expansion}.

\bibliographystyle{alpha}
\bibliography{ref}

\end{document}